\documentclass[conference]{IEEEtran}
\IEEEoverridecommandlockouts

\usepackage{cite}
\usepackage{amsmath}
\usepackage{graphicx}
\usepackage{booktabs}
\usepackage{xcolor}
\usepackage{url}
\usepackage[hidelinks]{hyperref}
\graphicspath{{figure_flat/}{figure/}}
\newcommand{\whitefig}[2][]{\begingroup\setlength{\fboxsep}{0pt}\colorbox{white}{\includegraphics[#1]{#2}}\endgroup}

\begin{document}

\title{KMAP-E: A Knowledge-Graph Controlled LLM Peer Learning System with Evidence Traces}

\author{\IEEEauthorblockN{Kosei Nakazono and Qiang Ma\,\href{https://orcid.org/0000-0003-3430-9244}{\includegraphics[width=8pt]{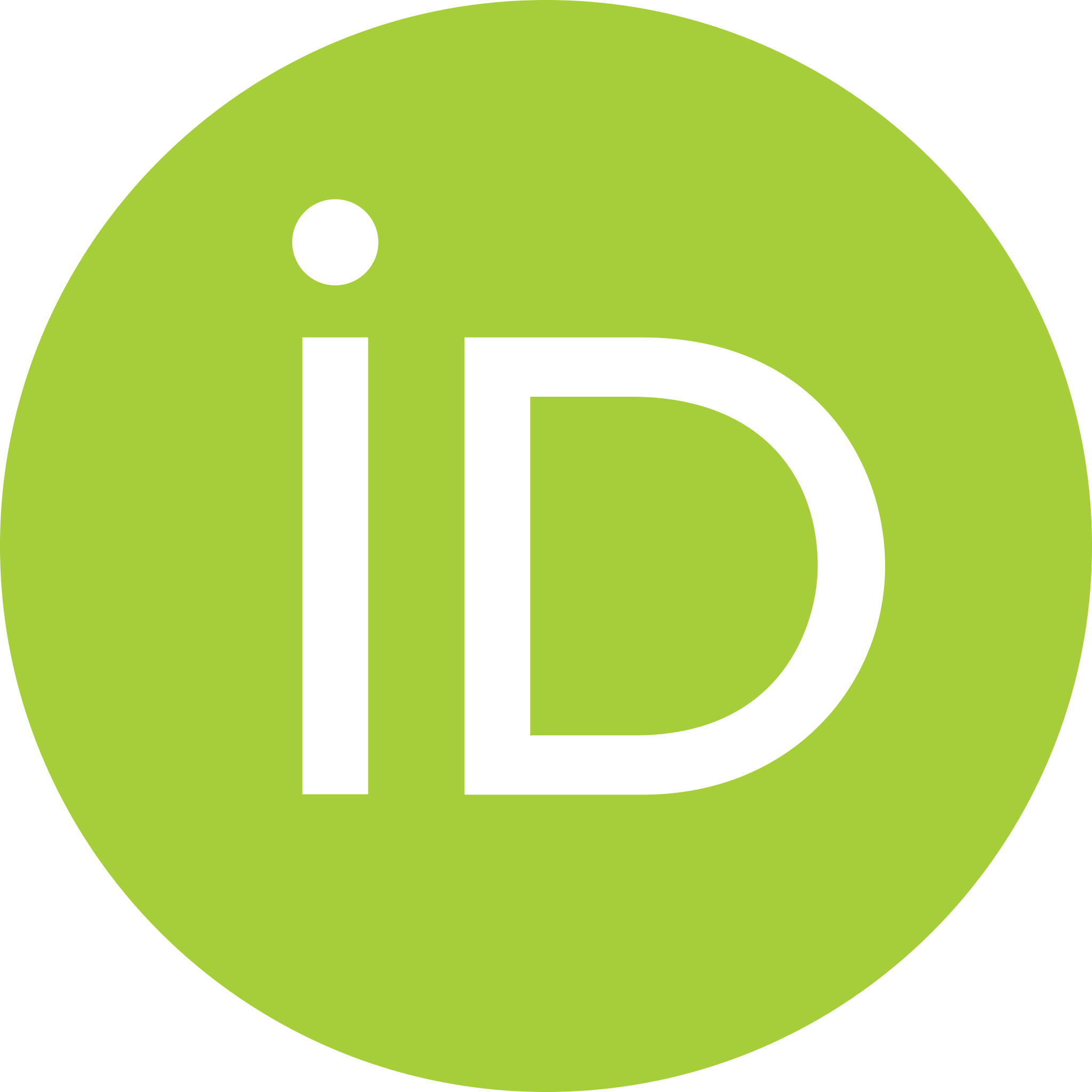}}}
\IEEEauthorblockA{Kyoto Institute of Technology\\
Matsugasaki, Sakyo-ku, Kyoto 606--8585, Japan\\
\{na913420ka85@gmail.com, qiang@kit.ac.jp\}}
\thanks{This work was partly supported by JSPS KAKENHI (No. 23K28094 and No. 26K23812).}}

\maketitle

\begin{abstract}
Large language model (LLM) tutors can reduce learners' opportunities to explain and correct ideas when they disclose answers too early. We present KMAP-E, an evidence-reporting extension of the KMAP multi-agent peer-learning architecture. KMAP-E controls the educational context supplied to LLM agents with a prerequisite graph, scoped peer subgraphs, and access changes based on recorded dialogue evidence. An eight-state interaction record, an explicit action inventory, and turn constraints expose the policy used to select speakers and moves. These records are control variables rather than validated measures of learner knowledge, and graph scoping cannot remove an LLM's parametric knowledge. We report a formative between-subjects pilot with nine students. In 60-minute sessions, KMAP-E's mean test-score gain was 56.7 score units, compared with 100.0 for a definition-focused baseline and 126.7 for a prompt-based knowledge-control baseline. KMAP-E received the highest perceived dialogue-diversity rating (4.67/5), but showed neither a short-session test-gain advantage nor a group-level advantage in exploratory LLM-coded dialogue labels. Thus, the contribution is an auditable control design and a transparent account of its observed trade-offs, not evidence of learning effectiveness.
\end{abstract}


\section{Introduction}

LLM-based learning systems can explain and give feedback on demand. The same capability can undermine peer learning: if an agent immediately provides a correct answer, the learner may not retrieve, compare, explain, or repair an idea. A prompt such as ``act like a novice'' does not by itself make an LLM a reliable peer. It neither specifies what instructional material the agent may use nor defines when the learner should be challenged, supported, or asked to teach.

KMAP-E addresses this as a knowledge-control problem for a multi-agent dialogue. It models instructional material as a prerequisite graph and gives each peer agent an explicitly permitted subgraph. An access controller changes these subgraphs as dialogue provides interaction evidence. A scheduler then selects both the next speaker and an explicit dialogue action: explanation, question, repair, topic transition, or a controlled erroneous claim. The design therefore exposes decisions that a role prompt leaves implicit.

Two distinctions bound the claim. First, KMAP-E controls \emph{supplied educational context}; it cannot erase information encoded in an LLM's parameters. Second, its eight states record observable interaction evidence, not a diagnostic assessment of learner mastery. These boundaries matter because a seemingly peer-like response may still leak parametric knowledge, and a fluent utterance may not establish durable understanding.

We report the complete small pilot rather than selecting favorable outcomes. The pilot's primary pattern is unfavorable for short-session knowledge gain, while participants rated KMAP-E's dialogue as more diverse. This contrast motivates an engineering account of what the system actually controlled and an evaluation account of what remains unestablished. Our contributions are:
\begin{itemize}
\item an inspectable architecture that uses a prerequisite graph to scope educational context across peer agents;
\item an operational state/action model and scheduling constraints that make a peer-dialogue policy observable; and
\item a transparent $n=9$ formative study, including process traces and unfavorable outcome patterns, to identify the design's trade-offs and evaluation requirements.
\end{itemize}

\section{Background and Design Position}

LLM learning systems use roles, prompts, and pedagogical workflows to shape interaction. PeerGPT and SimClass simulate peers or classrooms \cite{PeerGPT,SimClass}; guidance-oriented tutors elicit reflection \cite{Guidelines}; and guardrailed systems constrain dialogue with predefined structures \cite{chowdhury_autotutor_2024}. AutoTutor elicits and refines learner explanations through mixed-initiative turns \cite{graesser_autotutor_2005}. KMAP differs in its graph-scoped allocation of instructional context to multiple peers.

In Betty's Brain, learners teach an agent through a shared representation \cite{biswas_learning_2005}. Productive failure places problem solving before direct instruction \cite{kapur_productive_2008}. KMAP similarly creates opportunities to explain and correct ideas, but uses asymmetric peer contexts and scheduled dialogue actions. Its system-generated errors require separate validation of detection and repair.

Knowledge-graph/LLM systems commonly retrieve or aggregate graph information to improve factual coverage and reasoning \cite{GRAG,G-Retriever,GraphRAG}. KMAP uses a graph in the converse direction: it defines what instructional material is presently available to a peer. Multi-agent education systems also divide teacher, learner, generation, and validation roles \cite{AutoFeedback,FACET,AgentTutor}. KMAP instead distributes instructional context asymmetrically so that a learner may need to explain or correct an agent. It extends the authors' earlier graph-based learning support work \cite{deim_2025_nakazono} from activity support to controlled multi-agent dialogue.

An earlier DEXA version introduced KMAP and summarized the nine-participant pilot \cite{nakazono_dexa_2026}. We call the present evidence-reporting extension \emph{KMAP-E}, where E denotes \emph{Evidence}. Table~\ref{tab:dexa-delta} distinguishes the shared architecture and data from this paper's additional reporting. KMAP-E adds no learner-facing mechanism or participants.

\begin{table}[t]
\caption{Relationship to the earlier DEXA paper.}
\label{tab:dexa-delta}
\centering
\footnotesize
\begin{tabular}{p{.20\columnwidth}p{.70\columnwidth}}
\toprule
Shared & Graph-scoped peers, access controller, scheduler, and nine-participant pilot \\
Added here & Transition rules and turn constraints; session-level traces and individual outcomes; explicit evidence boundary \\
\bottomrule
\end{tabular}
\end{table}

The state vocabulary is informed by the revised Bloom taxonomy's distinction among remembering, understanding, applying, analyzing, evaluating, and creating \cite{forehand2005bloom}. It is not an implementation of that taxonomy. In this work, a state is a system record used to select the next move; Bloom labels are separately used only for exploratory analysis of dialogue logs.

\section{KMAP Architecture}

\subsection{System Boundary and Interaction Loop}

Let $G=(V,E)$ be a directed textbook graph in which $(v_i,v_j)\in E$ means that $v_i$ is a prerequisite of $v_j$. A learner query $q_0$ identifies a target and a prerequisite scope. At turn $t$, peer agent $a$ receives an accessible subgraph $G_a^t=(V_a^t,E_a^t)$, dialogue history $H_t$, and scheduled action $\pi_t$:
\begin{equation}
 y_t=A_{\mathrm{peer}}(H_t,\pi_t,G_a^t).
\end{equation}
Only $G_a^t$ is supplied as the agent's instructional context. The design consequently offers a traceable policy for context selection, but not a guarantee that the underlying LLM will never state related parametric knowledge. A deployment that requires strict non-disclosure additionally needs output verification and teacher-curated source material.

\begin{figure*}[t]
\centering
\whitefig[width=.82\textwidth]{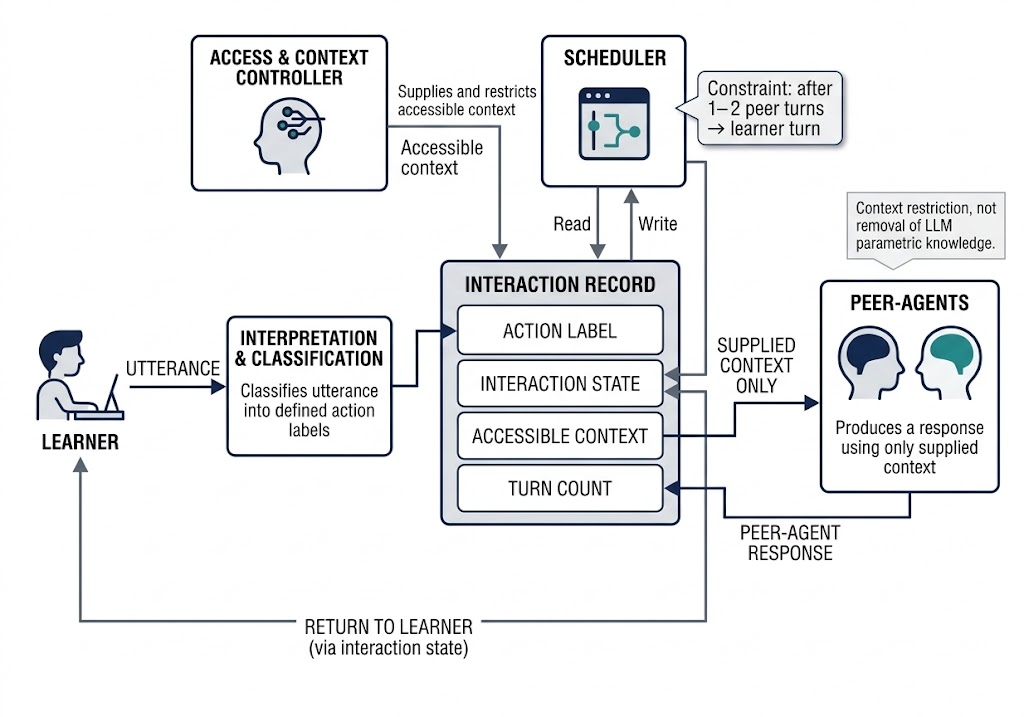}
\caption{KMAP system overview, reused from the master's thesis. The controller interprets learner utterances, selects a speaker and action, and updates the context supplied to peer agents. ``Access'' is an input-context restriction, not a claim that an LLM's parametric knowledge is removed.}
\label{fig:overview}
\end{figure*}

Figure~\ref{fig:overview} reproduces the system overview used in the formative study. KMAP receives a learner utterance, records a controlled action/state interpretation, changes accessible context, and requests a speaker-action decision. Peer turns are limited to one or two consecutive turns before the learner receives the floor. This constraint makes the conversational burden visible rather than allowing a scheduler to produce an unbounded agent monologue.

\subsection{Peer Contexts and Initial Allocation}

\begin{figure}[t]
\centering
\whitefig[width=\columnwidth]{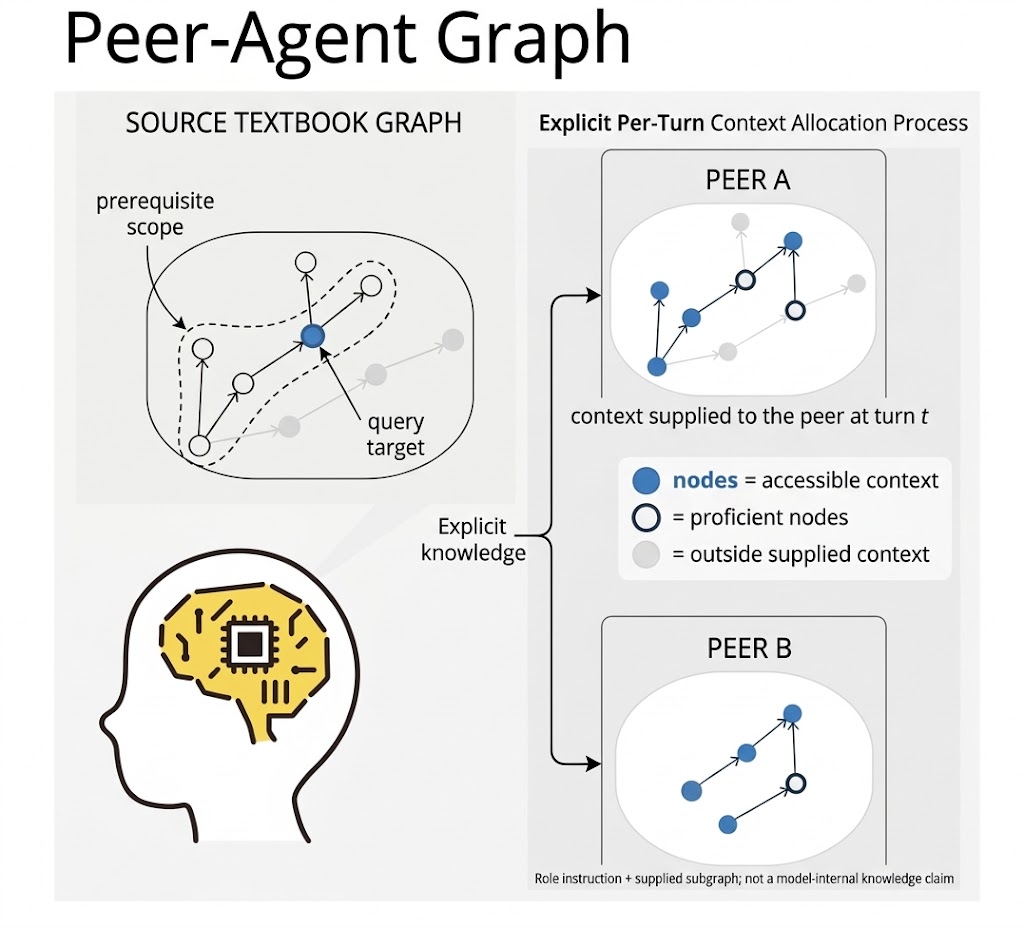}
\caption{Per-agent knowledge structure, reused from the master's thesis. A query-local subgraph is identified, then accessible and proficient nodes are maintained separately for each peer.}
\label{fig:peers}
\end{figure}

KMAP first traces prerequisite paths from the query target to nodes already available as foundations. For each peer agent, one path is selected as a proficient set $V^a_{\mathrm{prof}}$. Remaining nodes are distributed in proportion to an agent-level parameter $K_a$. The resulting agents have different permitted contexts and role instructions while discussing the same instructional target. Figure~\ref{fig:peers} depicts this per-agent subgraph construction.

The implementation represents an agent as one level above the learner on a proficient node and one level below on a non-proficient node. This is an instruction-generation device for producing complementary peer roles; it does not mean an agent literally possesses human-like knowledge at a corresponding level. An agent loses the right to discuss a node only when its assigned operational state is zero. Thus the graph controls access at the topic level while the action policy controls the form of an utterance.

\subsection{Dialogue Actions and Interaction States}

\begin{figure*}[t]
\centering
\whitefig[width=.75\textwidth]{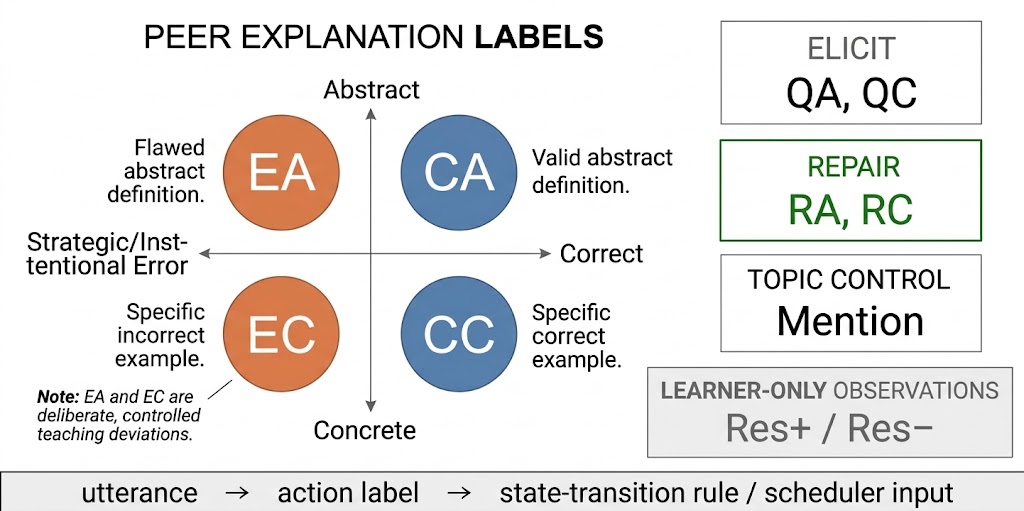}
\caption{Dialogue-action inventory, reused from the master's thesis.}
\label{fig:actions}
\end{figure*}

KMAP distinguishes the form of an explanation from whether the content is correct. Figure~\ref{fig:actions} organizes correct and erroneous explanations by abstract (definition/principle) and concrete (example/application) form. CA and CC provide correct abstract and concrete content; EA and EC deliberately present an error in the corresponding form. QA/QC request abstract/concrete explanations, RA/RC repair them, and \textit{Mention} moves to a prerequisite or subsequent topic. Positive and negative responses are reserved for learner utterances that do not fit these substantive labels.

\begin{figure}[t]
\centering
\whitefig[width=.95\columnwidth]{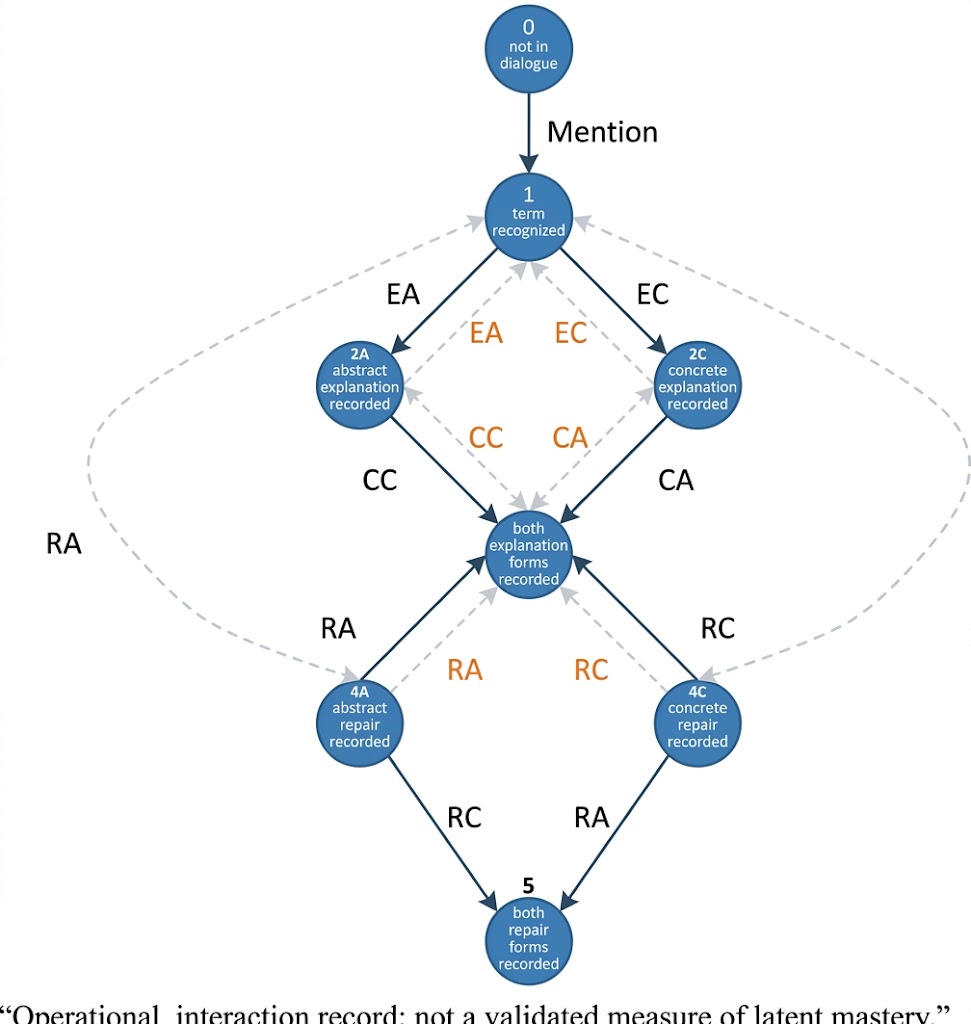}
\caption{Eight-state interaction-control diagram, reused from the master's thesis. The states are interaction-control records rather than a validated learner model.}
\label{fig:states}
\end{figure}

The state space is
\begin{equation}
 \mathcal{S}=\{0,1,2_A,2_C,3,4_A,4_C,5\}.
\end{equation}
State 0 denotes a topic absent from the dialogue; state 1 records recognition. States $2_A$ and $2_C$ record an abstract or concrete explanation, state 3 records both forms, and states $4_A$/$4_C$ record a repair in the respective form. State 5 requires repair evidence in both forms. The state diagram in Fig.~\ref{fig:states} is the original implementation artifact. In this paper, its labels mean increasingly demanding \emph{interaction evidence}; they are not claims about unconscious use or mastery beyond the dialogue.

The recorded transition function is deterministic once an action label is available. Table~\ref{tab:transitions} gives the non-identity rules used in the experiment. For a learner turn, the action classifier maps a substantive utterance into the same vocabulary before this function is applied. This makes the controller inspectable, but it also makes classifier error a direct threat to the state estimate. The study did not include a human-adjudicated validation set or agreement statistics for these labels.

\begin{table*}[t]
\caption{Operational non-identity state transitions used by KMAP. $A$ and $C$ denote abstract and concrete form. Unlisted action-state pairs preserve the state.}
\label{tab:transitions}
\centering
\small
\begin{tabular}{c l c@{\qquad}c l c}
\toprule
Current & Action condition & Next & Current & Action condition & Next \\
\midrule
$0$ & Mention & $1$ & $1$ & CA / CC & $2_A$ / $2_C$ \\
$1,2_A,2_C,3$ & RA / RC & $4_A$ / $4_C$ & $2_A$ & CC / EA & $3$ / $1$ \\
$2_C$ & CA / EC & $3$ / $1$ & $3$ & EC / EA & $2_A$ / $2_C$ \\
$4_A$ & EA / RC & $3$ / $5$ & $4_C$ & EC / RA & $3$ / $5$ \\
$5$ & EC / EA & $4_A$ / $4_C$ & & & \\
\bottomrule
\end{tabular}
\end{table*}

\subsection{Access Controller}

The access controller supplements, rather than replaces, the rule-based transitions. It applies structural heuristics to avoid revisiting every prerequisite. The first releases a shared prerequisite when multiple accessible advanced nodes depend on it. The second releases an intermediate node $m$ when accessible nodes $b$ and $a$ are connected by a path $b\rightarrow\cdots\rightarrow m\rightarrow\cdots\rightarrow a$. These are dialogue-flow assumptions: release means that a topic becomes available for contextualized discussion, not that the learner has demonstrably acquired it.

\begin{figure*}[t]
\centering
\whitefig[width=.60\textwidth]{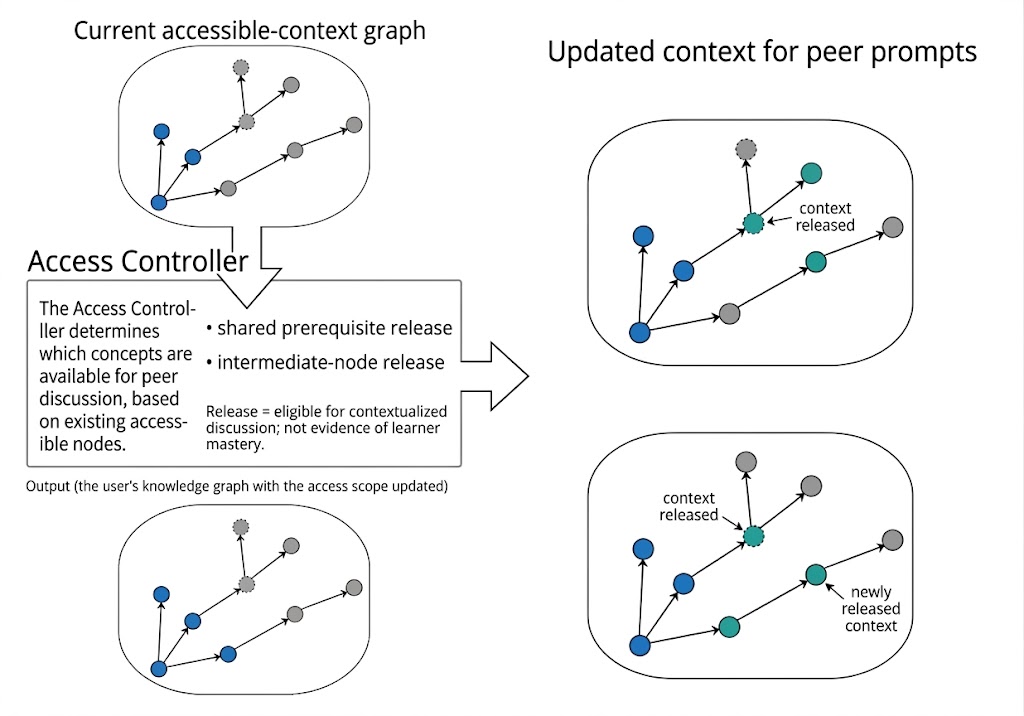}
\caption{Access-controller mechanism, reused from the master's thesis. A release changes dialogue context; it is not a mastery inference.}
\label{fig:access}
\end{figure*}

\begin{figure*}[t]
\centering
\begin{minipage}[b]{.44\textwidth}
\centering
\whitefig[width=\linewidth]{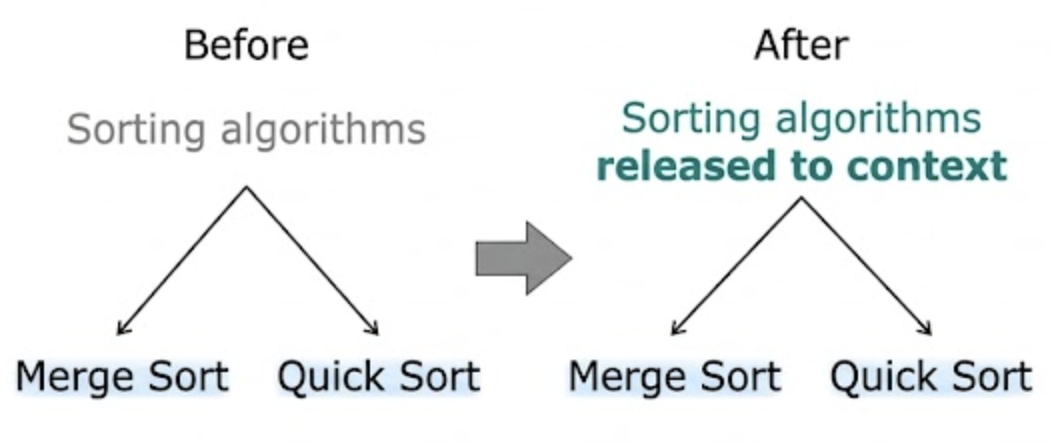}
\end{minipage}\hfill
\begin{minipage}[b]{.44\textwidth}
\centering
\whitefig[width=\linewidth]{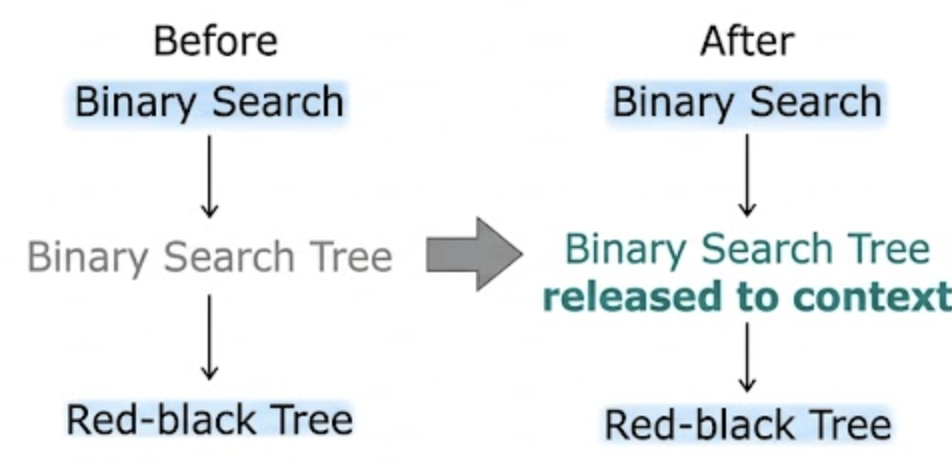}
\end{minipage}
\caption{Graph-based release patterns, reused from the master's thesis. Red denotes newly accessible material.}
\label{fig:access-examples}
\end{figure*}

Figure~\ref{fig:access} gives the thesis's original implementation depiction, and Fig.~\ref{fig:access-examples} gives two examples. In the upper example, access to two advanced sorting concepts releases their shared ``sorting algorithms'' prerequisite. In the lower example, access to ``binary search'' and ``red-black tree'' releases the intermediate ``binary search tree.'' If later elicitation reveals a gap, the scheduler can return the dialogue to that topic. The rules reduce redundant exposition but may also skip test-relevant coverage, a trade-off considered in Section~\ref{sec:discussion}.

\subsection{Scheduler and Turn Constraints}

At each step, the scheduler receives the history, learner state vector, peer contexts, and strategy memory:
\begin{equation}
 (a_t^*,\pi_t^*)=\mathrm{Scheduler}(H_t,S_u(t),\{G_a^t\}_a,M_t).
\end{equation}
An analysis component assesses whether the current strategy should continue and proposes a change when needed; a decision component chooses the speaker-action pair. It considers logical continuity, conversational naturalness, speaker imbalance, anticipated reward change in the \emph{recorded} state, and novelty relative to strategy memory. The implementation requests candidates from the peers rather than letting a single agent perpetually nominate itself.

This is a deliberative control description, not a numeric optimization algorithm with reported weights. Its hard constraints are more concrete: a candidate must be grounded in the selected peer context, it must be compatible with the current topic and action record, and the learner receives the next turn after a randomly selected one or two peer turns. Errors (EA/EC) are available only as explicitly labeled actions after instructional support. The pilot did not enforce immediate verification of each error; deployment would require such a recovery rule.

\section{Formative Pilot Study}

\subsection{Research Question and Design}

The pilot is a feasibility evaluation: \emph{what actions occur when the complete KMAP architecture is used in a short learning session, and what descriptive outcomes accompany them?} It cannot establish learning effectiveness or isolate the effects of graph scoping, scheduling, and controlled errors.

Nine Kyoto Institute of Technology undergraduate and graduate students who had completed an information-science course were randomly assigned to three between-subject conditions ($n=3$ each) and were not told their assigned system. The material was a 29-node textbook graph derived from ACE educational knowledge graphs \cite{ACE_dataset}, based on Wikipedia articles about computational complexity theory, data types, and data structures. Participants discussed Bloom filters, red-black trees, and AVL trees for 20 minutes each (60 minutes total).

The \textbf{KMAP} condition used graph-scoped peers, the access controller, and the scheduler. The \textbf{definition baseline} used definitional context without KMAP's state, graph-access, or strategic-action mechanisms. The \textbf{knowledge-control baseline} (KC) added a simple prompt asking the agent to ask questions once it judged that the learner had sufficient knowledge. The comparison is consequently a comparison of bundled systems, not a factorial ablation.

The procedure was a 30-item pre-test (10 items per target topic), the 60-minute dialogue, the \emph{same} post-test, and a questionnaire. Gemini 3.0 Pro generated the test items. Same-test gain supports a direct within-participant comparison, but it also admits recall and practice effects. The three questionnaire items used five-point ratings for comfort, mental fatigue, and perceived diversity of system utterances. Gemini 3.0 Pro also coded learner utterances with six revised-Bloom labels, encoded Remembering=1 through Creating=6. There were no independent human coders, prompt-level reliability study, or inter-rater reliability estimate; this coding is exploratory only.

\subsection{Execution Trace: Did KMAP Exercise Its Policy?}

Table~\ref{tab:actions-log} aggregates \emph{learner-turn classifications} in the nine KMAP sessions; Table~\ref{tab:session-actions} gives their session-level distribution. Four learner utterances were labeled EA/EC and one was labeled RA/RC. These are not counts of peer-generated controlled errors or their repair. Inspection of the peer-turn logs found six EA/EC labels and three RA/RC labels. None of these labels was independently adjudicated.

One AVL-tree exchange illustrates error recovery. After a peer suggested that balance serves appearance rather than search efficiency, the learner corrected it. The peer then placed smaller and larger keys on the wrong sides of a root. The learner challenged the placement, and the peer corrected the example in its next turn. This local sequence does not establish reliable recovery: the second challenge was labeled QC rather than repair, and correction was not audited across sessions.

\begin{table}[t]
\caption{Learner-turn action labels in the nine KMAP sessions. Labels were not independently adjudicated.}
\label{tab:actions-log}
\centering
\footnotesize
\begin{tabular}{l r@{\quad}l r}
\toprule
Logged label & Count & Logged label & Count \\
\midrule
CA + CC & 10 & EA + EC & 4 \\
QA + QC & 11 & RA + RC & 1 \\
Mention & 12 & Response (+) & 13 \\
Response (-) & 4 & Total & 55 \\
\bottomrule
\end{tabular}
\end{table}

\subsection{Outcomes}

Table~\ref{tab:test} reports all test scores. KMAP's mean gain was 56.7 score units, lower than the definition baseline's 100.0 and KC's 126.7. With three participants per condition, no inferential test is warranted and the pre-test means differ across conditions. Still, the direction does not support a claim that KMAP improved short-session test performance.

\begin{table*}[t]
\caption{Pilot test results. Entries list all three participant scores; means are descriptive.}
\label{tab:test}
\centering
\small
\begin{tabular}{lccc}
\toprule
Condition & Pre-test & Post-test & Gain \\
\midrule
KMAP & 50, 150, 190 (130.0) & 160, 170, 230 (186.7) & 110, 20, 40 (56.7) \\
Definition baseline & 110, 90, 110 (103.3) & 220, 180, 210 (203.3) & 110, 90, 100 (100.0) \\
KC & 70, 170, 110 (116.7) & 220, 250, 260 (243.3) & 150, 80, 150 (126.7) \\
\bottomrule
\end{tabular}
\end{table*}

KMAP received the highest reported diversity score (4.67/5). Its mean fatigue rating (2.00) was below the definition baseline's 3.33 but above KC's 1.67; comfort was lower for KMAP than for both alternatives. These are direct participant reports, not validated measures of cognitive load or engagement. Table~\ref{tab:questionnaire} retains individual values to show the small sample rather than presenting only means.

\begin{table*}[t]
\caption{Pilot questionnaire ratings. Entries list all three participant ratings; parentheses give descriptive means.}
\label{tab:questionnaire}
\centering
\small
\begin{tabular}{lccc}
\toprule
Condition & Comfort & Mental fatigue & Dialogue diversity \\
\midrule
KMAP & 3, 2, 2 (2.33) & 1, 3, 2 (2.00) & 5, 5, 4 (4.67) \\
Definition baseline & 2, 4, 4 (3.33) & 4, 3, 3 (3.33) & 2, 3, 2 (2.33) \\
KC & 5, 3, 2 (3.33) & 1, 2, 2 (1.67) & 5, 3, 3 (3.67) \\
\bottomrule
\end{tabular}
\end{table*}

The exploratory dialogue labels do not show a KMAP-wide cognitive-level advantage (Table~\ref{tab:bloom}). Per-participant KMAP means were 2.05, 3.50, and 2.00, while KC's were 3.23, 2.53, and 2.50. One KMAP participant reached a session average of 3.60, higher than the highest session average for the definition baseline (3.00) and KC (3.40). A single case, particularly under LLM-only coding, cannot identify an effect of controlled errors, access control, or any other component.

\begin{table}[t]
\caption{Exploratory revised-Bloom coding of learner utterances. Scores use Remembering=1 through Creating=6.}
\label{tab:bloom}
\centering
\footnotesize
\begin{tabular}{lcc}
\toprule
Condition & Participant means & Highest session \\
\midrule
KMAP & 2.05, 3.50, 2.00 & 3.60 \\
Definition baseline & 2.17, 2.38, 2.41 & 3.00 \\
KC & 3.23, 2.53, 2.50 & 3.40 \\
\bottomrule
\end{tabular}
\end{table}

\section{Discussion and Limits}
\label{sec:discussion}

The pilot shows that KMAP logged graph-scoped contexts and distinct peer and learner action forms. Participants rated its dialogue as more diverse, but the observed actions do not establish a learning benefit. The lower comfort rating warrants study alongside dialogue diversity and test gain.

The lower KMAP gain has several plausible, non-exclusive explanations. The definition baseline can deliver test-relevant material more directly. KMAP confines peer context to graph-scoped definitions and examples, so coverage may be incomplete when test items require information no active peer context provides. Finally, 20 minutes per unfamiliar topic may not be enough to move from initial exposition through elicitation and correction, which is the stage where controlled errors are intended to be useful. The experiment cannot decide among these explanations because it changes multiple components at once.

Five limits shape the next evaluation. First, $n=3$ per condition and unequal pre-test means preclude an effectiveness inference. Second, the same generated test was reused, with no delayed assessment. Third, state/action and Bloom labels lack human validation. Fourth, the study covers one 29-node graph and three topics. Fifth, graph scoping cannot guarantee grounding, and error recovery was not reliably measured. A preregistered study should determine sample size by power analysis, stratify or adjust for prior knowledge, and use alternate-form and delayed tests. Component tests should compare graph scoping with unrestricted context, scheduling with a fixed action policy, and controlled errors with otherwise matched error-free dialogue. Outcomes should include knowledge gain, comfort, coverage, and human-adjudicated error detection and correction.

\section{Conclusion}

KMAP makes a multi-agent LLM peer-learning policy inspectable: a prerequisite graph scopes supplied educational context, an eight-state record tracks interaction evidence, and a scheduler selects explicit dialogue actions. The formative pilot does not show an advantage for KMAP on short-session knowledge gain or group-level exploratory cognitive coding. It does show higher perceived dialogue diversity and provides an execution trace of the proposed control policy. The appropriate conclusion is a testable design hypothesis: structured peer dialogue may be valuable when its grounding, safety, time cost, and individual components are evaluated more rigorously than this pilot allows.

\section{Evidence Boundary}

Table~\ref{tab:boundary} separates implementation evidence from educational claims. This distinction is necessary for a system in which a mechanism can be fully specified while its instructional benefit remains uncertain. The figures, transition rules, and logs make the architecture inspectable; they do not substitute for tests of grounding, reliable state classification, learning, or retention. Conversely, the unfavorable pilot outcome does not invalidate the value of explicit control; it identifies which mechanism-level properties require separate evaluation.

\begin{table*}[t]
\caption{Reporting boundary: evidence available in this paper and claims excluded by that evidence.}
\label{tab:boundary}
\centering
\small
\begin{tabular}{p{.24\textwidth}p{.35\textwidth}p{.29\textwidth}}
\toprule
Mechanism & Evidence reported here & Claim not established \\
\midrule
Graph-scoped context & Per-agent subgraph construction, graph-release rules, and architecture figures & The LLM cannot reveal related parametric knowledge or unsupported content \\
State/action controller & Full non-identity transition table and logged action labels & State equals learner mastery, or labels are accurate without human validation \\
Controlled errors & Six peer EA/EC labels; one observed correction sequence & Errors were consistently detected, corrected, safe, or beneficial \\
Bundled KMAP system & Raw pilot test, questionnaire, and exploratory coding results & Any component caused an outcome or KMAP improves learning/retention \\
\bottomrule
\end{tabular}
\end{table*}

\begin{table*}[t]
\caption{Session-level learner-turn action labels. BF=Bloom filter, RBT=red-black tree, and AVL=AVL tree. Res$-$ and Res$+$ are learner negative and positive responses.}
\label{tab:session-actions}
\centering
\tiny
\begin{tabular}{ccrrrrrrrrrrr}
\toprule
Participant & Topic & CA & CC & EA & EC & QA & QC & RA & RC & Res$-$ & Res$+$ & Men. \\
\midrule
A & BF  & 1&1&0&0&0&1&0&0&1&1&1 \\
A & RBT & 2&0&0&0&2&0&0&0&0&1&2 \\
A & AVL & 1&1&0&0&0&1&1&0&0&2&2 \\
B & BF  & 0&0&0&0&0&1&0&0&2&1&2 \\
B & RBT & 0&0&1&0&2&0&0&0&0&1&1 \\
B & AVL & 1&0&0&1&0&0&0&0&0&1&1 \\
C & BF  & 1&0&0&0&0&2&0&0&0&1&1 \\
C & RBT & 1&1&0&0&0&1&0&0&1&2&1 \\
C & AVL & 0&0&2&0&0&1&0&0&0&3&1 \\
\bottomrule
\end{tabular}
\end{table*}

\clearpage
\bibliographystyle{IEEEtran}
\bibliography{sample,kmap}

\end{document}